\documentclass[a4paper,11pt]{article}
\usepackage{amssymb}
\usepackage{pos}
\usepackage{longtable}
\usepackage{booktabs,colortbl}
\usepackage{multirow}
\usepackage{amsmath}
\usepackage{bbm}
\usepackage[utf8]{inputenc}
\usepackage{pdflscape}
\usepackage{xspace}
\usepackage[caption=false]{subfig}
\usepackage{nicefrac}
\usepackage{graphicx}
\usepackage{mathtools}
\usepackage{nccfoots}
\usepackage{tikz}
\usetikzlibrary{calc,positioning}
\usepackage{bm}
\usepackage{titlesec}
\usepackage{mciteplus}

\newlength{\bibitemsep}
\newlength{\bibparskip}
\let\oldthebibliography\thebibliography
\renewcommand\thebibliography[1]{%
  \oldthebibliography{#1}%
  \setlength{\parskip}{\bibitemsep}%
  \setlength{\itemsep}{\bibparskip}%
}

\usepackage[all,cmtip]{xy}
\newlength{\xywd}
\newcommand{\xyrightarrow}[2][]{%
  \sbox{0}{$\scriptstyle#1$}%
  \xywd=\wd0
  \sbox{0}{$\scriptstyle#2$}%
  \ifdim\wd0>\xywd \xywd=\wd0 \fi
  \xymatrix@C\dimexpr\xywd+1em\relax{{}\ar[r]^{#2}_{#1}&{}}%
}

\newcommand{\rep}[1]{\ensuremath\boldsymbol{#1}}

\newcommand{\Z}[1]{\ensuremath{\mathbbm{Z}_{#1}}} 

\newcommand{\I}{\mathrm{i}}

\usepackage{xcolor}
\definecolor{darkgreen}{HTML}{109930}
\definecolor{pink}{rgb}{0.858, 0.188, 0.478}

\title{RG fixed points from 
Outer Automorphisms \\ and Goofy Transformations}
\ShortTitle{RG fixed points from 
Outer Automorphisms and Goofy Transformations}

\author*[a]{Andreas Trautner}

\affiliation[a]{CFTP, Departamento de F\'isica, Instituto Superior T\'ecnico, Universidade de Lisboa, \\ Avenida Rovisco Pais 1, 1049 Lisboa, Portugal}

\emailAdd{andreas.trautner@tecnico.ulisboa.pt}

\abstract{%
The existence of an outer automorphism~(Out) provides a sufficient condition for the existence of an RG fixed hypersurface (fixed point, separatrix) in the renormalization group~(RG) flow of a Quantum Field Theory~(QFT). This gives a systematic way to derive non-perturbative all-order constraints on the RG beta functions and provides the mathematical underpinning of 't Hooft's technical naturalness argument. The beta function constraints and associated RG fixed hypersurfaces can be computed non-perturbatively. Besides well known exact symmetries, we also discuss the recently discovered so-called goofy transformations. Even though goofy transformations are, by definition, explicitly broken by kinetic terms, they can give rise to all-order stable RG fixed points and we use the Out constraints to explain why this is the case. Since goofy transformations can control bare scalar mass parameters and scalar portal couplings, they provide the starting point for a new class of solutions to the electroweak scale hierarchy problem.}

\FullConference{13th International Conference on the Exact Renormalization Group (ERG2026)\\
1-5 September 2026\\
University of Sussex, UK\\}

\begin{document}
\maketitle

\section{Introduction}
Symmetries are important because they explain conservation laws~\cite{Noether:1918zz} that even survive quantum corrections if the corresponding symmetry is anomaly free.
Here we present a general new insight about the structure of quantum corrections:\vspace{-0.1cm} 
\begin{center}
The existence of a consistent \textbf{outer automorphism~(Out)} is a sufficient condition for the existence of an associated \textbf{renormalization group~(RG)} \textbf{fixed point (FP)} (fixed hypersurface/submanifold, separatrix) in the parameter space of a \textbf{quantum field theory~(QFT)}~\cite{deBoer:2026ktb}. 
 \end{center}
\vspace{-0.1cm}
Our argumentation applies non-perturbatively and enables an exact symmetry-based computation of RG fixed points. It is based on the insight that existing Outs\footnote{%
For a collection of works that provide an introduction to Outs in QFTs see e.g.~\cite{Grimus:1995zi, Fallbacher:2015rea,Fallbacher:2015upf, Trautner:2016ezn, Trautner:2017vlz, Doring:2024kdg}.} 
automatically act as a symmetry of the fully coupled system of Gell-Mann-Low RG $\beta$ functions~\cite{Stueckelberg:1952hma,Gell-Mann:1954yli,Callan:1970yg,Symanzik:1970rt}, which thereby has symmetries that are not symmetries of the action. 
Our findings provide a formalization and generalization of 't Hooft's technical naturalness argument~\cite{tHooft:1979rat}, and also give a rigorous justification for spurion techniques~\cite{Wentzel:1956zz,Oppenheimer:1956hfa,Durr:1962vea,Wilson:1969zs} which are commonly used to constrain the all-order functional form of the RG equations (RGEs)~\cite{Yamada:1994id,Jack:1997pa,Hisano:1997ua, Jack:1998iy}.

So-called ``goofy'' transformations~(trafos) recently received attention~\cite{Ferreira:2023dke,Pilaftsis:2024uub, Haber:2025cbb, Ferreira:2025ate,Trautner:2025yxz, deBoer:2025jhc, Trautner:2025prm, Kuncinas:2025uty,deMedeirosVarzielas:2026jsk,deMedeirosVarzielas:2026svz,
Grzadkowski:2026gkx,Ferreira:2026ccg, Pilaftsis:2026wyw,Chacko:2026wmv}, specifically because they give rise to new all-order stable RG fixed points that do not permit an explanation by regular symmetries~\cite{Ferreira:2023dke}. In bipartite distinction to regular trafos, goofy trafos can be defined by their non-trivial action on the (gauge-)kinetic terms of a theory~\cite{Trautner:2025yxz}.
Our Out-based argument~\cite{deBoer:2026ktb} straightforwardly carries over to goofy trafos, where was originally applied to explain the all-order stability of the associated FPs~\cite{Trautner:2025yxz}. The central insight for the goofy case is that the ``couplings'' of the kinetic terms, i.e.\ the wave function renormalization~(WFR) coefficients, must be included in the RG discussion as Out covariant objects, i.e.\ non-trivially transforming ``goofy spurions.''
While Outs dictate the all-order structure of the fully-coupled system of $\beta$ functions (including anomalous dimensions) this does not directly explain the all-order stability of the goofy FPs, as the goofy trafos are generically explicitly broken by the presence of non-trivially transforming kinetic terms. A second important step in understanding the all-order stability of goofy trafos, hence, is to understand that the explicit breaking by kinetic terms \textit{can} be \textit{soft}\footnote{%
\label{fot:softbreaking}
By ``soft'' breaking we mean explicit symmetry 
breaking by operators in such a way that the breaking does not feed back in the RG flow to re-generate other symmetry breaking operators. This definition is consistent e.g.\ with the use for soft SUSY breaking, or soft breaking by mass terms and other relevant operators. What is new here is that the explicit breaking of (goofy) symmetries by naively marginal dimension-$4$ kinetic terms can be soft in specific cases.}
in a technical sense.

\section{RG stable parameters and symmetries}
There is a common perception that a preserved symmetry is a necessary and sufficient condition for an RG stable parameter relation.\footnote{%
Strictly speaking, it is known that this shall be understood also post a potential \textit{soft} breaking of a symmetry.}
This folk wisdom is based on the technical naturalness argument of 't Hooft~\cite{tHooft:1979rat}, who argued that
\begin{equation}
 \beta_g~\equiv~\mu\frac{\mathrm{d}\,g}{\mathrm{d}\mu}~\propto~g \qquad\text{\textbf{iff}}\qquad g\rightarrow0~\text{enhances the symmetry,}
\end{equation}
where $\beta_g$ is the RG beta function of a coupling parameter $g$, and $\mu$ the RG scale.
A formal proof of this has never been given to the best of our knowledge. Recently we have given a proof incl.\ the generalization to goofy transformations in~\cite{deBoer:2026ktb}.

Our Out based argument (i) does not require perturbation theory, (ii) applies to parameters of all mass dimensions, (iii) applies to cases with more than one non-trivially transforming covariant (therefore, provides a derivation of the commonly used spurion logic), and (iv) also applies to so-called goofy transformations.

\section{Outer automorphisms, the RG flow and FPs}
In short: Possible \textit{prospective} symmetries of a theory act as Outs,\footnote{%
The only other logically possible alternative to Outs are so-called unorthodox extensions~\cite{Doring:2024kdg}.} therefore, are equivalent to (linear) maps within the parameter space of a theory~\cite{Fallbacher:2015rea}. The couplings transform covariantly (can be grouped into irreducible spurions), and this trafo is carried over to the $\beta$ functions. This implies all-order non-perturbative constraints on the $\beta$ functions that allow one to compute the fixed points associated with all existing Outs. 

Schematically, a Lagrangian is given by $G$-invariant operators $\mathcal{O}_n[\phi]$ and couplings $\lambda_n$ as
\begin{equation}
 \mathcal{L}[\phi]~=~\sum_n \lambda_n \mathcal{O}_n[\phi]\;\qquad\text{invariant under $G$}\qquad\phi_{\rep{r}}\mapsto\rho_{\rep{r}}(g)\phi_{\rep{r}}\;\quad\forall g\in G\;.
\end{equation}
The action of an Out $u:\,g\mapsto u(g)$ (and $u:\,\rep{r}\mapsto\rep{r'}$) on fields is given by 
\begin{equation}\label{eq:OutAct}
 \phi_{\rep{r}}\mapsto U \phi'_{\rep{r'}}\;,\qquad\text{where $U$ must fulfill}\qquad
 U\rho_{\rep{r'}}(g)U^{-1}~=~\rho_{\rep{r}}(u(g)),\;\forall\,g\,\in\,G\;.
\end{equation}
This trafo does not change the form of all symmetry constraints on $\mathcal{O}_n[\phi]$, hence, preserves the exact functional form of all operators (and thereby also the exact functional form of all $\beta$ functions). However, the Out is not a symmetry by assumption. It turns out that the action of a consistent Out can equivalently be described by a non-trivial mapping in the parameter space of the theory, 
\begin{equation}
\vec{\lambda}\mapsto F(\vec\lambda)=\mathcal{U}\vec{\lambda}\;,
\end{equation}
with a function $F(\vec\lambda)$ that depends on the Out and is linear in all present examples. The couplings transform covariantly and can be grouped into irreps (spurions) under the action of Outs~\cite{Fallbacher:2015rea,deBoer:2026ktb}.

The $\beta$ functions of the couplings are defined via
\begin{equation}
\beta_{\vec\lambda}~\equiv~\mu\frac{\mathrm{d}\,\vec\lambda}{\mathrm{d} \mu}~=~\vec{f}(\lambda_1,\lambda_2,\dots)\;,
\end{equation}
with $\vec{f}$ denoting a set of coupled non-linear functions of the parameters. By definition, the $\beta_{\vec{\lambda}}$ functions transform covariantly under the Out and in \textit{the same irreps} as the couplings~$\vec{\lambda}$ themselves. Hence, the mere existence of a consistent Out requires the non-perturbatively exact constraint
\begin{equation}\label{eq:ConstOut}
\mathcal{U}\beta_{\vec\lambda}~\stackrel{!}{=}~\left[\left.\vec{f}(\vec{\lambda})\,\right|_{\vec\lambda\rightarrow\mathcal{U}\vec\lambda}\right]\;.
\end{equation}
This constraint has to be fulfilled \textit{everywhere in the parameter space} and for \textit{every possible} Out \textit{simultaneously}. This shows that the symmetry of the fully coupled system of $\beta$-functions is larger than the symmetry of the action.

The constraint~\eqref{eq:ConstOut} implies that $\beta_{\vec{\lambda}'}$ of some irreducibly transforming couplings $\vec\lambda'$ can only be spanned, to all orders, by combinations of couplings that transform in the same irrep as $\vec{\lambda}'$ itself. 
As all non-trivially transforming 
covariant combinations of couplings have to vanish at the Out-enhanced point, this automatically implies the vanishing of $\beta_{\vec{\lambda}'}$ there.
Hence, the mere existence of an Out is a sufficient condition for the existence of the associated all-order RG fixed point.

\section{Standard Model CP transformation as trivial example}
Schematically, the CP Out of the SM maps the irreps of all SM groups as $\rep{r}\leftrightarrow\rep{r^*}$ and acts on the fields as: $\phi(x,t)\mapsto U\phi^*(-x,t)$~\cite{Grimus:1995zi, Trautner:2016ezn}. Equivalent to the action on the fields, this trafo can be described by the parameter space mapping $\delta_{\mathrm{CKM}}\equiv\delta\mapsto-\delta$.\footnote{
For simplicity we disregard other sources of CP violation here.
}
Since the parameters transform covariantly, also the $\beta$-functions have to transform covariantly. As the only CP-odd parameter (the only CP-odd ``spurion'') is $\delta$ itself, one finds that to all orders,
\begin{equation}\label{eq:CKMConstr}
\beta_\delta\,\equiv\,\mu\frac{\mathrm{d}\,\delta}{\mathrm{d}\mu}\,\stackrel{!}{=}\,\delta\times f_{\mathrm{CP-inv.}}(\delta^2,\lambda,\dots)\;,
\end{equation}
where $f_{\mathrm{CP-inv.}}$ denotes a CP invariant function of the parameters. 
As an immediate consequence there is an RG fixed point $\beta_\delta=0$ on the parameter hypersurface where $\delta=0$. On this hypersurface, the CP Out joins the symmetries of the theory. However, the constraint \eqref{eq:CKMConstr} applies everywhere in the parameter space, even far away from the region $\delta=0$. The exact same argument applies to all (consistent) Outs, incl.\ goofy trafos that we will discuss next.

\section{Definition of regular and goofy transformations}
There is a naive perception that (gauge-)kinetic terms would be invariant under \textit{all possible} transformations. However, this is not the case.
We can use the transformation behavior of the kinetic term to define the bipartite distinction:\\[0.2cm]
\begin{minipage}[c]{0.4\textwidth}\centering
 \textit{\textbf{Regular}} transformations \\ act \underline{\textbf{trivially}} on kinetic terms,
 \end{minipage}
\hspace{0.3cm}$\boldsymbol{\longleftrightarrow}$\hspace{0.3cm} 
\begin{minipage}[c]{0.4\textwidth}\centering
 \vspace{0.15cm}
 \textit{\textbf{Goofy}} transformations \\
 act \underline{\textbf{non-trivially}} on kinetic terms. 
\end{minipage}\\[0.2cm]
\noindent We stress that it is crucial here to distinguish between exactly preserved \textit{symmetries} and possible but not necessarily preserved \textit{transformations}. A goofy trafo cannot be an \textit{exact} symmetry in a \textit{fully dynamical} theory with full-rank kinetic term. However,
goofy trafos can exist as consistent Outs, and, therefore, have a nontrivial constraining effect on the RGEs.

\section{Example toy model}
\begin{figure*}[!t!]
 \includegraphics[height=0.115\textwidth]{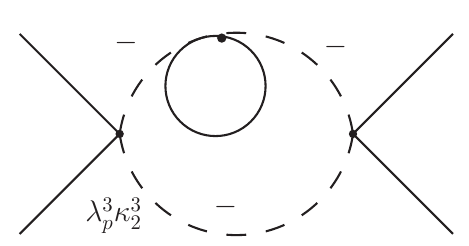}
 \includegraphics[height=0.11\textwidth]{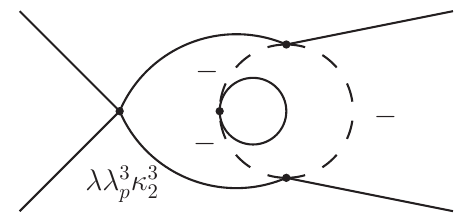}
 \includegraphics[height=0.11\textwidth]{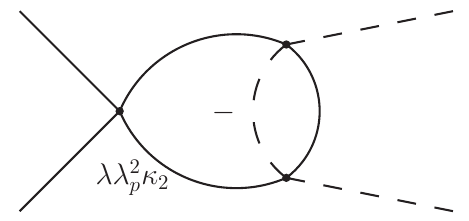}
 \includegraphics[height=0.11\textwidth]{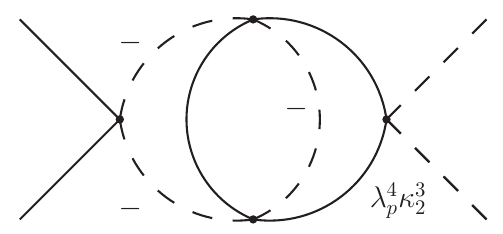}
\caption{\label{fig:loops}
Exemplary contributions to $\beta_\lambda$ (left two) and $\beta_{\lambda_p}$ (right two) at the two- and three-loop level. Propagators of $\phi_1$ ($\phi_2$) are drawn as solid (dashed) lines. We display the parametric order as well as the $\kappa_2$ sign flips of the $\phi_2$-propagator corresponding to goofy transformation $w$.
}
\end{figure*}
\noindent Consider a QFT of real scalar fields $\vec{\phi}=(\phi_1, \phi_2)\in\mathbb{R}^2$, invariant under transformation
\begin{align*}
\vec{\phi}\mapsto \sigma_a \vec{\phi}\qquad \text{with Pauli matrices}\qquad a=1~\text{and}~3\;.
\end{align*}
The canonical invariant Lagrangian with WFR $\kappa_{1,2}$ included is
\vspace{-0.5cm}
\begin{align}
\mathcal{L}~=~
\kappa_1\left(\partial_\mu\phi_1\right)^2
 + \kappa_2\left(\partial_\mu\phi_2\right)^2 -
m^2\left(\phi_1^2+\phi_2^2\right)-
\overbrace{\lambda\left(\phi_1^4+\phi_2^4\right)-2\lambda_p\,\phi_1^2\phi_2^2\;}^{=:V_4}.
\end{align}
This theory has three RG fixed hyperplanes, originally found from the perturbative RG flow~\cite{Iliopoulos:1980zd,Berezhiani:2024rth}
\begin{align}\vspace{-0.2cm}
 &\boldsymbol{\textcolor{red}{(i)\,\lambda\,=\,\lambda_p}},& &\boldsymbol{\textcolor{darkgreen}{(ii)\,\lambda_p=0}},& &\boldsymbol{\textcolor{darkgreen}{(iii)\,\lambda_p\,=\,3\lambda}}.&
\end{align}%
\noindent
The overall $D_8\cong\langle\sigma_1,\sigma_3\rangle$ has an $\mathrm{Out}(D_8)\cong\Z{2}$ ($u$ below) that explains the all-order fixed point~$(i)$.\footnote{%
Region $(i)$ has an accidental $\mathrm{O}(2)$~\cite{Berezhiani:2024rth} which does not contradict any of our arguments.
One may also view it as an accidental symmetry of working at the renormalizable order.} Furthermore, there is an accidental \textit{goofy} symmetry of the quartic potential $V_4$ given by $\vec{\phi}\mapsto\sigma_2\vec{\phi}$.\footnote{%
This trafo is explicitly but softly broken by generic $\kappa_{1,2}$ and $m^2$. One may note that the region with $\kappa_1=-\kappa_2$ and $m^2_1=-m^2_2$ preserves the trafos with $\sigma_{2,3}$ (but not $\sigma_1$) as \textit{regular} symmetries ($=$invariant kinetic term). But this is just the original theory written in a non-canonical basis and does not explain the original goofy symmetric RG fixed points.}
The full symmetry group of $V_4$, hence, is the Pauli group $P=\langle\sigma_1,\sigma_2,\sigma_3\rangle$.
Its outer automorphism group $\mathrm{Out}(P)=D_{12}$ can be generated by\footnote{%
$u$ and $w$ generate the full closure $\langle P,D_{12}\rangle\cong\mathrm{SG}[192,963]$ (see GAP~\cite{GAP4})
with $D_{12}=\mathrm{Out}(P)=\mathrm{SG}[192,963]/P$. Closing only up to inner automorphisms is a common feature of explicit realizations of Outs.}
\begin{align}
&
\textcolor{red}{u}:\;\vec{\phi}\mapsto\begin{pmatrix}
    1 & \phantom{-}1\\
    1& -1 \\
   \end{pmatrix}\frac{\vec{\phi}}{\sqrt{2}}\;,
   & &\text{and}&
&
\textcolor{darkgreen}{w}:\;\vec{\phi}\mapsto \begin{pmatrix}
    1 &  \\ & \I
   \end{pmatrix}\vec{\phi}\;.
   &
\end{align}
The equivalent actions on the couplings correspond to 
\begin{align}
&\textcolor{red}{u}:\;
\begin{pmatrix}
  \lambda \\ \lambda_p
 \end{pmatrix}
 \mapsto
 \frac{1}{2}
 \begin{pmatrix}
 1 & \phantom{-}1 \\ 3 & -1
 \end{pmatrix}
 \begin{pmatrix}
   \lambda \\ \lambda_p
 \end{pmatrix}\;,
 &
&\text{and}&
&\textcolor{darkgreen}{w}:\;\left(\lambda, \lambda_p, \boldsymbol{m_2^2}, \boldsymbol{\kappa_2}\right)\mapsto\left(\lambda, -\lambda_p, \boldsymbol{-m_2^2}, \boldsymbol{-\kappa_2}\right).
 &
\end{align}
The parameter relations required to preserve $u$, $w$, or $uwu^{-1}$ correspond to the RG fixed points
$\boldsymbol{\textcolor{red}{(i)\,\lambda\,=\,\lambda_p}}$, $\boldsymbol{\textcolor{darkgreen}{(ii)\,\lambda_p=0}}$, or $\boldsymbol{\textcolor{darkgreen}{(iii)\,\lambda_p\,=\,3\lambda}}.$
The trafos $w$ and $uwu^{-1}$ are goofy, implying these are explicitly broken by (some of the) kinetic terms and mass terms. Despite this explicit breaking, the corresponding quartic RG fixed points are stable to all orders. We will see that this is because the explicit breaking by kinetic terms (and mass terms) is soft in the present case.

The existence of Outs constrains the structure of the $\beta$ functions to all orders. Consider e.g.\ the goofy Out $w$. The corresponding non-perturbative, all-order exact constraint on the system of quartic $\beta$ functions is given by 
\begin{equation}\label{eq:D8BetaConstraintW}
\begin{pmatrix}
1 & \\ & -1 
\end{pmatrix}
\begin{pmatrix}
\beta_{\lambda} \\
\beta_{\lambda_p} \\
\end{pmatrix}
\stackrel{!}{=}
\left.
\begin{pmatrix}
 \beta_{\lambda}(\lambda,\lambda_p,\kappa_2,\dots) \\
 \beta_{\lambda_p}(\lambda,\lambda_p,\kappa_2,\dots)
\end{pmatrix}
\right|_{\lambda_p\mapsto-\lambda_p,\,\boldsymbol{\kappa_2\mapsto-\kappa_2}}\;.
\end{equation}
This implies that the exact form of $\beta_{\lambda_p}$ is constrained to be
\begin{equation}
 \beta_{\lambda_p}=\lambda_p \times f_{+}(\lambda,\lambda_p^2,\kappa_2^2)+ \boldsymbol{\kappa_2}\times g_{+}(\lambda,\lambda_p^2,\kappa_2^2)\;,
\end{equation}
with $w$-invariant functions $f_+$ and $g_+$. The kinetic term sign flip is crucial for the  
structure of $\beta$ functions. For example, it explains why $\beta_{\lambda_p}$ can have a quadratic dependence on $\lambda_p$ proportional to $\lambda\lambda_p^2\kappa_2$, and that $\beta_\lambda$ can have a cubic dependence proportional to $\lambda_p^3\kappa_2^3$, see Fig.~\ref{fig:loops}. We have explicitly confirmed~\eqref{eq:D8BetaConstraintW} at 3-loop level using~\cite{Sartore:2020gou,Thomsen:2021ncy}, manually taking into account internal propagator sign flips of $\phi_2$ diagram by diagram.\footnote{
Of course, Out constraints can also be used to compute or at least constrain the RGEs~\cite{deBoer:2026ktb}; more examples in~\cite{deBoer:2025ncy}.}

As can be shown by a simple diagrammatic argument, $g_+\propto\lambda_p^2$ here. This implies that $\left.\beta_{\lambda_p}\right|_{\lambda_p=0}=0$, even if $\kappa_2\neq0$, showing that the breaking of $w$ by the kinetic term here is indeed soft, in the sense that it does not regenerate other goofy breaking operators in the RG running.
Hence, in parameter region $(ii)\,\lambda_p=0$, one has $\beta_{\lambda_p}=0$ to all orders (even if $\kappa_2\neq0$) explaining the all-order RG fixed point as consequence of the softly broken goofy trafo. 
Region $(iii)$ is explained in exactly the same way as it corresponds to $uwu^{-1}$, i.e.\ it is related to $(ii)$ by conjugation with $u$.

\section{Controlling mass terms and scalar portals}
Goofy trafos unavoidably act non-trivially on mass terms. In the example above, trafo $w$ corresponds to a mapping $(m_1^2,m_2^2)\mapsto(m_1^2,-m_2^2)$. In the goofy-symmetric parameter space $\lambda_p=0$ (even for soft breaking with $\kappa_{2}\neq0$), the situation $m_1\neq0$, $m_2=0$ is stable under quantum corrections \textit{to all orders}. This is easy to digest here, as $\lambda_p=0$ is a $\phi_1$-$\phi_2$-decoupling regime. This shows that goofy trafos can control scalar portals as well as mass parameters, thereby giving rise to  radiatively stable mass gaps. 
Hence, goofy trafos offer a new starting point to address the EW hierarchy problem~\cite{Trautner:2025yxz, deBoer:2025jhc, Trautner:2025prm}. Together with a goofy Higgs also fermions have to trafo goofy in order to allow Yukawa couplings, thereby relating goofy trafos to the origin of flavor and CP violation~\cite{Trautner:2025prm}. This connection also has been made in goofy multi-Higgs models~\cite{Kuncinas:2025uty, Ferreira:2026ccg, deMedeirosVarzielas:2026jsk, deMedeirosVarzielas:2026svz}.

\section{Conclusions}
Outs expose how the system of $\beta$ functions has symmetries the action does not have. The mere existence of an Out implies a sufficient condition for an RG fixed point (fixed hypersurface), which provides a new non-perturbative Out-based computation of RG fixed points allowing for a formalization and generalization of 't Hooft's technical naturalness argument. The fixed points are maintained even if the corresponding Out is explicitly broken, \textit{if} the breaking is soft.

To understand all RG fixed points of any QFT, it is mandatory to include goofy transformations. By definition, goofy trafos act non-trivially on the (gauge-)kinetic terms. This opens up the discussion to a new class of symmetry transformations that were overlooked until recently. The concept of goofy trafos is so fundamental that it might as well matter for classical mechanics \textit{etc.}
Despite the explicit breaking of goofy trafos by (at least some) kinetic terms, we have seen that such a breaking \textit{can} be soft, in which case goofy parameter relations are stable to all orders in RG evolution. Also examples are known where the breaking of the goofy trafo is hard~\cite{Trautner:2025yxz}, in which case (Out controlled and loop suppressed) RG corrections to goofy-symmetric RG boundary conditions are computable.

Many of the most important puzzles in our theoretical understanding of Nature can be related to goofy transformations, e.g.\ the origin of the EW hierarchy, flavor, or CP violation. Parameter regions of \textit{exact} goofy symmetry (i.e.\ where some kinetic terms vanish) are RG fixed points at which a QFT dynamically approaches a quasi-classical regime for some of the fields, referred to as ``dynamical classicalization.'' Rescaling the kinetic term in such cases shows that they correspond to strongly coupled regimes, and may also be related to the existence of Landau poles~\cite{Trautner:2025yxz}.

Altogether, outer automorphisms incl.\ their goofy subvariants lead the way to previously unexplored regimes of QFT and can be related to many fundamental questions about Nature. It will be interesting to gather more knowledge about them in the future; at least \textit{I} cannot think about QFT without Outs and goofy transformations anymore.

\titlespacing*{\section}{0pt}{3.5ex}{0pt}
\section*{Acknowledgements}
Many thanks to my collaborators on these topics, T.\ de Boer, C.\ D\"oring, M.\ Fallbacher. The work of A.T.\ is supported by the Portuguese Funda\c{c}\~ao para a Ci\^encia e a Tecnologia (FCT) through projects \href{https://doi.org/10.54499/2023.06787.CEECIND/CP2830/CT0005}{2023.06787.CEECIND},
\href{https://doi.org/10.54499/UID/00777/2025}{UID/00777/2025},
\href{https://doi.org/10.54499/UID/PRR/00777/2025}{UID/PRR/00777/2025},
\href{https://doi.org/10.54499/UID/PRR2/00777/20250}{UID/PRR2/00777/2025},
partially funded through POCTI (FEDER), COMPETE, QREN, PRR, and the EU.

\setlength{\bibitemsep}{0pt}
\footnotesize
\bibliographystyle{iopart-num}
\bibliography{bib}
\end{document}